\documentclass[10pt,aps,prb,twocolumn,amsmath,floatfix,longbibliography,a4paper]{revtex4-2}

\usepackage{graphicx}
\usepackage{subcaption}
\usepackage{hyperref}
\usepackage{textcomp}
\usepackage{microtype}
\usepackage{multirow}

\usepackage{tikz}
\usetikzlibrary{positioning,arrows.meta}

\hypersetup{
  unicode=false,            
  pdftoolbar=true,          
  pdfmenubar=true,          
  pdffitwindow=false,       
  pdfstartview={FitH},      
  colorlinks=true,          
  linkcolor=blue,           
  citecolor=red,            
  bookmarksdepth=2,
  pdfauthor={Daria Kyvala (https://orcid.org/0000-0002-2603-6453)},
  pdfkeywords={porous titanium prothesyses, percolation model, osseointegration, biological suitability of implantats}
}

\def\0{\phantom{0}}

\makeatletter

\renewenvironment{table}{%
   \setlength{\@tempdima}{\abovecaptionskip}%
   \setlength{\abovecaptionskip}{\belowcaptionskip}%
   \setlength{\belowcaptionskip}{\@tempdima}%
   \@float{table}}%
  {\end@float}
\renewenvironment{table*}{%
   \setlength{\@tempdima}{\abovecaptionskip}%
   \setlength{\abovecaptionskip}{\belowcaptionskip}%
   \setlength{\belowcaptionskip}{\@tempdima}%
   \@dblfloat{table}}%
  {\end@dblfloat}

\def\bibsection{%
 \par
 \onecolumngrid@push
 \begingroup
  \baselineskip20\p@
  \bib@device{\textwidth}{245.5\p@}%
 \endgroup
 \nobreak\@nobreaktrue
 \addvspace{13\p@}%
 \par
 \onecolumngrid@pop
}%

\begin{document}

\title{Percolation-based model of the time-dependent elastic properties of \\porous titanium–bone tissue composites}
\author{Daria K\'{y}vala}
\email{medvedeva@fzu.cz}
\affiliation{Institute of Physics (FZU), Czech Academy of Sciences, Na Slovance 2, 182 00 Praha, Czech Republic}

\date{\today}

\begin{abstract}
Changes in the mechanical properties of implanted metallic scaffold into a bone depend not only on the amount and its maturation, but also on ability of the ingrown bone to form a mechanically connected network within the scaffold pores.
This work presents an effective percolation model for calculating the time-dependent evolution of the Young's modulus of a titanium-bone biocomposite. The model was applied to previously reported experimental data for titanium scaffolds with porosities of  30, 40 and 50\%.

Two competing mechanisms were considered by two alternative hypotheses. The first hypothesis assumes that a connected bone network is formed at an early stage and is followed by subsequent tissue maturation. 
In other words, percolation and the formation of a large connected cluster within the pore space occur earlier than the major maturation of the bone tissue. 
The second hypothesis assumes that newly formed bone has only a weak mechanical impact before maturation and the main increase in the elastic modulus occurs later, when a percolating cluster is formed by already matured bone tissue. 
Both hypotheses reproduce the experimental data, although H1 provides a better fit with fewer adjustable parameters, supporting the early-connectivity scenario.

The proposed model provides a minimal description of bone filling, connectivity and maturation, relating these processes to the macroscopic stiffness without explicitly resolving the spatial mechanobiology of the scaffold. 
The results demonstrate how alternative assumptions about bone network formation and maturation can be examined within a common mechanical framework. 
The model provides a basis for further development towards predictive descriptions of bone growth and scaffold–tissue interaction.

\end{abstract}

\maketitle

\section{Introduction}
Porous scaffolds contain an interconnected three-dimensional pore space of irregular geometry that provides an environment for bone ingrowth and represent a promising strategy for the regeneration and mechanical restoration of large bone defects~\cite{Loh2013}. A variety of mathematical approaches have been developed to describe bone regeneration within and on the surface of porous implants, ranging from phenomenological and reaction-diffusion models to spatially resolved finite-element and mechanobiological frameworks~\cite{SanzHerrera2008,Moreo2009,Pobloth2018,PerierMetz2020}. 
These approaches can effectively describe cell migration, tissue differentiation, local mechanical stimuli and the spatial evolution of regenerating tissue. 
However, when the evolution of the effective mechanical properties of the biocomposite is considered, the amount of newly formed bone tissue alone is insufficient to characterize the process. 
Isolated regions of bone tissue may fill individual pores without forming a continuous load-bearing network, while a substantial mechanical contribution is expected only when these regions become sufficiently interconnected to transfer load through the scaffold.
This transition from isolated bone formation to an interconnected mechanically effective network naturally motivates a percolation-based description.

Percolation concepts previously have been applied to bone-reconstruction materials by describing vascularization as a threshold process preceding subsequent tissue evolution~\cite{Barbotteau2003}. Later these approaches were extended to coupled vascular and osseous networks with an explicit connection to mechanical continuity~\cite{Mely2012}. Recently it was shown that the evolution of bone-implant interface stiffness demonstrates a percolation-like behaviour~\cite{Xie2021}. 
Such a description is particularly relevant to porous titanium–bone composites. Experimental results show that the presence of newly formed bone tissue within the pores does not immediately result in a measurable increase in composite stiffness, while continued bone formation and maturation are accompanied by an increase in the effective Young's modulus~\cite{Rubshtein2015,Sun2022}. 
The distinction between bone filling, network connectivity and tissue maturation therefore suggests treating these processes separately in relating bone ingrowth to the macroscopic mechanical response of the biocomposite.

In this work an effective percolation-based description is presented to distinguish the contributions of bone filling, network connectivity and tissue maturation to the time-dependent Young's modulus of porous titanium–bone composites. Comparing two alternative sequences of connectivity development and maturation, the model allows to examine, which mechanisms are consistent with the observed mechanical evolution and which of them cannot be distinguished based on the available experimental data.

The presented model is evaluated using previously reported in vivo measurements of the Young's modulus of porous titanium-bone composites during a process of osseointegration \cite{Rubshtein2015,Rubshtein2017}. These data are particularly suitable for the present purpose because they provide the time evolution of the effective elastic modulus, while the extended dataset additionally makes it possible to investigate how the mechanical response depends on scaffold porosity.

\section{Approximation of time-dependent bone maturation in porous titanium}

\subsubsection{Rabbit-derived maturation kinetics $M(t)$}

To describe the temporal evolution of the biological component, the mature-bone fraction $M(t)$ was used. 
This quantity characterizes the proportion of mature tissue in total amount of  newly formed bone. It is used here as a general measure of bone maturation.

Rubshtein et al.~\cite{Rubshtein2015} measured the mature-bone fraction in rabbits at 4, 16 and 52 weeks and approximated its time dependence by a second-order polynomial. 
This polynomial describes the measured time interval reasonably well, but cannot be extrapolated to long times because it does not approach a finite saturation value and eventually predicts a decrease in $M(t)$.

For the present model, the experimental data are represented instead by the minimal monotonic saturating function
\begin{equation}
    M(t) = M_{\infty} - A\exp(-kt),
    \label{eq:M_exp}
\end{equation}
where $M_{\infty}$ is the asymptotic matured bone fraction value, $A$ determines the difference between the initial and asymptotic values and $k$ is the characteristic maturation rate. The corresponding maturation rate is then 
\begin{equation}
    v_M(t) = \frac{dM}{dt} = Ak\exp(-kt).
    \label{eq:M_rate}
\end{equation}

The available data are consistent with relatively rapid maturation at early times, followed by a progressively slower approach to saturation. However, the small number of experimental points and their uncertainties do not allow the functional form of the maturation kinetics to be determined uniquely. Equation~\eqref{eq:M_exp} is therefore used as a phenomenological saturating approximation rather than as a microscopic model of bone formation.

For the calculations below, the maturation kinetics is represented by
\begin{align}
    M(t) &= 60.00 - 7.112\exp(-0.0376t),
\end{align}
and
\begin{align}
    v_M(t) &= 0.267\exp(-0.0376t),
\end{align}
where $M$ is expressed in percent and $t$ in weeks. The asymptotic value $M_{\infty}=60\%$ is close to the late-time experimental value of approximately $59\%$. Over the experimentally observed interval, the mature-bone fraction was increased by approximately 5 percentage points, from about $54\%$ to $59\%$.

\begin{figure}[t]
    \centering
    \includegraphics[width=\linewidth]{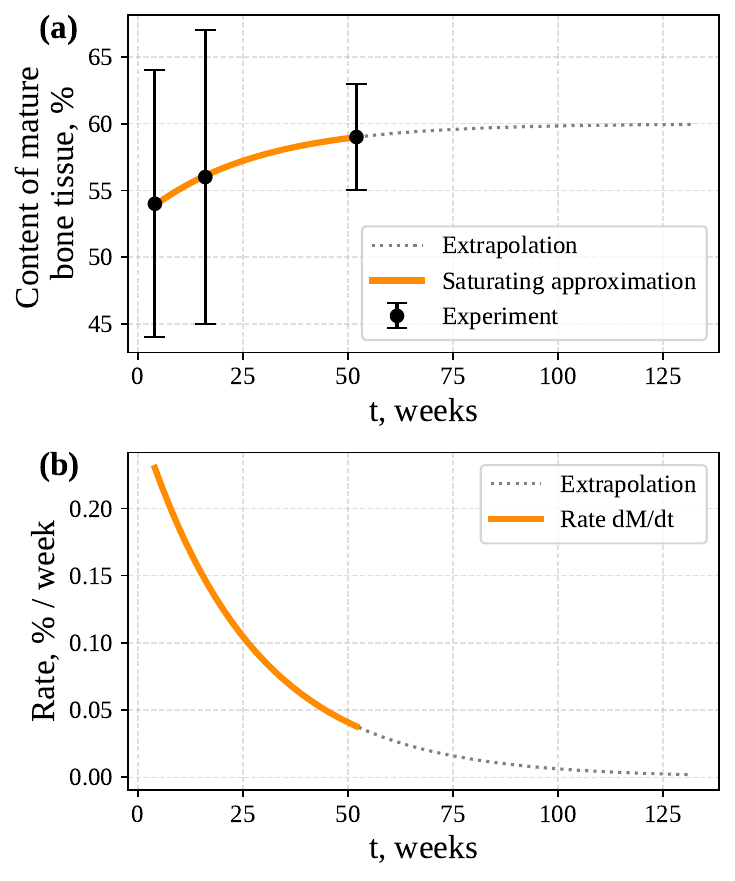}
    \caption{Saturation approximation of maturation kinetics of bone tissue:
    (a) time dependence of the mature-bone fraction in porous titanium, (b) the corresponding maturation rate $dM/dt$. Symbols denote experimental data obtained for rabbits in~\cite{Rubstein2012OsseointegrationOP}.}
    \label{fig:approx-pti}
\end{figure}

Figure~\ref{fig:approx-pti} shows the experimental data together with the saturating approximation and its time derivative. Solid curves indicate the experimentally covered time interval and dashed lines show the long-time extrapolation.

\subsubsection{Dimensionless maturation kinetics and interspecies time rescaling}

The maturation data, used to construct Eq.~\eqref{eq:M_exp}, were obtained from rabbit experiments, while the mechanical data, analysed in the present work, were obtained from experiments in sheep. Direct use of the rabbit time scale is therefore not justified, particularly at the early stage of osseointegration. Rubshtein~\textit{et al.}~\cite{Rubshtein2015} reported the largest disagreement between the numerical predictions and the experimental data obtained in sheep at implantation times shorter than approximately 8 weeks.

There is no clear basis for an assumption that the absolute maturation time is identical across different animal models. 
Therefore, only the normalized shape of the maturation process is retained. 
The normalized maturation process is defined as
\begin{equation}
    \bar{m}(t) = \frac{M(t)-M(t_0)}
         {M_{\infty}-M(t_0)},
    \qquad
    0\leq \bar{m}(t)\leq1,
    \label{eq:kin_func_of_mt}
\end{equation}
where $t_0$ denotes the beginning of the considered maturation process.
For the normalized exponential approximation for rabbits with $t_0=0$ this gives
\begin{equation}
    m_{\mathrm{r}}(t)
    = 1-\exp(-k_{\mathrm{r}}t),
\end{equation}
where $k_{\mathrm{r}}$ is the maturation rate constant, obtained from the rabbit data.

The normalized functional form of the maturation kinetics is assumed to be preserved across animal models, while its characteristic time scale can differ. The kinetics for another animal model is therefore written as
\begin{equation}
    m_{\mathrm{animal}}(t) = m_{\mathrm{rabbit}}(\lambda t),
    \label{eq:time_rescaling}
\end{equation}
where $\lambda$ is a dimensionless time-rescaling parameter. For~$\lambda<1$ maturation is slower than in the rabbit reference model, whereas $\lambda>1$ corresponds to a faster process.
For an exponential form of the reference kinetics Eq.~\eqref{eq:time_rescaling} becomes
\begin{equation}
    m_{\mathrm{animal}}(t) = 1-\exp(-\lambda k_{\mathrm{r}}t).
\end{equation}
Thus, $\lambda$ rescales the characteristic maturation time without changing the assumed functional form of the process.

\section{Models}
\label{sec:models}

\subsection{Experimental basis}
The experimental data, used in this work, were taken from previously reported in vivo studies of porous titanium scaffolds implanted in sheep \cite{Rubshtein2015,Rubshtein2017}. 
The biocomposite Young's modulus was measured after 4, 8, 24 and 52 weeks after implantation. 
The primary dataset used to construct and test the time-dependent model corresponds to a scaffold porosity of~$\phi=0.4$. 
Experimental data for~$\phi=0.3$ and~$0.5$ were subsequently used to examine whether the same model could reproduce the porosity dependence of the mechanical properties. 
Specification of the implants and mechanical tests are provided in~\cite{Rubshtein2015,Rubshtein2017}.

\subsection{Connectivity of the pore and bone networks}
\label{sec:percolation}

Two distinct connectivity aspects can be identified in the system.
The first one relates to the formation of a connected pore cluster for the given scaffold geometry.
The second one refers to the evolving bone phase within an already connected pore space, that is, whether the newly formed bone tissue itself forms a connected network.

For the titanium scaffolds, considered here, the first condition is already satisfied for all experimentally investigated porosities.
Rubshtein~\textit{et al.}~\cite{Rubshtein2017} estimated that, for this type of scaffold, the continuous pore network does not exist only for a porosity less then approximately~$\phi=0.16$.
Thus, the experimentally observed differences between the three scaffolds cannot be interpreted as a transition from a non-percolating to a percolating pore network.

Nevertheless, porosity strongly modifies both the geometry and the mechanical properties of the scaffold.
At~$\phi=0.50$ the sharper reduction in the Young's modulus was associated with the formation of interconnected macrochannels~\cite{Rubshtein2017}.
Therefore, bigger porosity simultaneously increases the space available for tissue ingrowth and reduces the mechanical dominance of the titanium matrix.

In this work percolation refers not to the pore network of the scaffold, but to the evolving connectivity of the newly formed bone tissue.
Bone may occupy multiple pores without forming a continuous structure capable of transmitting load across the scaffold.
The central assumption of the model is that a substantial mechanical contribution appears once a sufficiently connected bone network is formed.

\subsection{Effective mechanical contribution of bone}
\label{sec:S}

For each porosity the experimentally measured Young's modulus of the initial porous titanium scaffold is used as the mechanical reference state.

\textbf{Mechanical function of biocomposite formation.}
\begin{figure}[b]
    \centering
    \includegraphics[width=\linewidth]{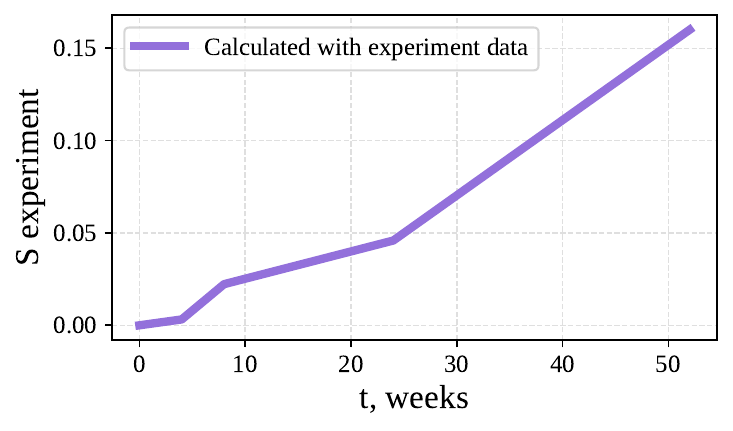}
    \caption{Experimental effective mechanical function $S_{\mathrm{exp}}(t)$,
defined by Eq.~\eqref{eq:S_exp}, for the scaffold with porosity
$\phi=0.40$. Experimental Young's moduli are taken from
Ref.~\cite{Rubshtein2017}.}
    \label{fig:S_experiment}
\end{figure}

In order to isolate the time-dependent mechanical contribution associated with osseointegration, the change of Young's modulus of biocomposite was defined as
\begin{equation}
    \Delta E_{\mathrm{bone}}(t)
    \equiv E_{\mathrm{BC}}(t)-E_{\mathrm{PTi}},
\end{equation}
where $E_{\mathrm{PTi}}$ is the Young's modulus of the clean porous titanium scaffold and $E_{\mathrm{BC}}(t)$ is the experimentally measured Young's modulus of the resulting biocomposite.
Then, the dimensionless effective mechanical function is
\begin{equation}
    S_{\mathrm{exp}}(t) =
    \frac{\Delta E_{\mathrm{bone}}(t)}{E_{\mathrm{bone}}}
    =
    \frac{E_{\mathrm{BC}}(t)-E_{\mathrm{PTi}}}
         {E_{\mathrm{bone}}},
    \label{eq:S_exp}
\end{equation}
where $E_{\mathrm{bone}}$ is used as a reference Young's modulus of mature bone (depends on a type of bone and can vary in mammals $7-30$ GPa for cortical bone \cite{CURREY2004549,BANDYOPADHYAY20101640,DOROZHKIN20101465}).
The quantity $S_{\mathrm{exp}}$ should be interpreted not as the total volume fraction of bone, a normalized measure of the effective bone-related contribution to the macroscopic stiffness of the biocomposite.
The experimental function $S_{\mathrm{exp}}(t)$ shows a strongly nonlinear behaviour [Fig.~\ref{fig:S_experiment}].
The effective mechanical contribution of bone remains small during the early stage of osseointegration and increases substantially at later times.
However, the available experimental time points do not uniquely determine, if this behaviour occurred by the early formation of a connected, but mechanically immature bone network, or from a later connectivity transition.
For this reason, two alternative hypotheses, H1 and H2, are considered below.

\textbf{Normalized bone maturing function.}
Considering that the process of bone maturation is similar for a majority of species, the normalized process will be used. The main description of this is in the Sec. \ref{subsubsec:time_scaling_for_other_animals}.
To distinguish early tissue formation from subsequent maturation, $t=8$ weeks is used as a reference level.
Then the model-specific mechanical maturation progress can be defined as follow:
\begin{equation}
    m(t)= \begin{cases}
            0, & m_{an}(t)\le m_{an}(8)\\[4pt]
            \dfrac{m_{an}(t)-m_{an}(8)}{1-m_{an}(8)},
            & m_{an}(t) > m_{an}(8),
          \end{cases}
    \label{eq:maturation_progress}
\end{equation}
here the index $an$ supposed to specify the $animal$.
The choice of $8$ weeks as reference time is motivated by the experimental observations of Rubshtein~\textit{et al.}~\cite{Rubshtein2015,Rubshtein2017}, who reported that bone tissue with different degrees of maturity is already presented in the scaffold pores after this period.

\textbf{Pore-filling function.}
The progressive filling of the available pore space by newly formed bone tissue is represented phenomenologically by the saturating function:
\begin{equation}
    B(t)=1-\exp(-k_B t).
\end{equation}
The available experiments do not provide a continuous time dependence of the bone-filled pore volume. This is the reason that $B(t)$ should not be interpreted as a directly measured histomorphometric bone fraction, but as a phenomenological representation of the progressive filling of the available pore space.

Rubshtein et al.~\cite{Rubshtein2015} reported that after 24 weeks the newly formed bone tissue completely filled the pore volume, still showing different degrees of maturity. To represent this experimentally observed near-complete filling without imposing exact saturation, the pore-filling rate is fixed by the phenomenological condition $B(24)=0.95$, giving $k_B=0.1248~\mathrm{week}^{-1}$. The sensitivity is presented in the Appendix \ref{App_kB_sens}.

\textbf{Coordination number and percolation threshold.}
The coordination number $z$ for porous titanium structure can lie in the wide range $3\le z\le12$~\cite{PhysRevE.80.036307,Klymenko2020,Aamer2025}, being a flexible parameter, which can depend on many factors and have a huge uncertainty~\cite{Moreira_2021}. Moreover, a constant over the sample volume is not necessarily the same as different pores can have a different value of $z$~\cite{Moreira_2014,Moreira_2021}.
For current purposes, the effective coordination number will be used. It is not independently identifiable from the available mechanical data. Varying $z$ within the range mentioned above, with re-optimization of the remaining model parameters, the main conclusions of the model remain unchanged. The sensitivity is presented in the Append \ref{App_sens_z}. The corresponding differences occur mainly in the curvature between the experimentally sampled time points and cannot be resolved reliably from the present sparse dataset and its uncertainties. Therefore, $z=8$ is a representative fixed value rather than interpreted as a uniquely determined structural coordination number.
Although the internal connectivity variable $n_b(t)$ and the associated threshold $n_c=1/(z-1)$ depend on $z$, the observable mechanical response is substantially less sensitive to this variation after parameter re-optimization.

\begin{figure}[t!]
    \centering
    \includegraphics[width=\linewidth]{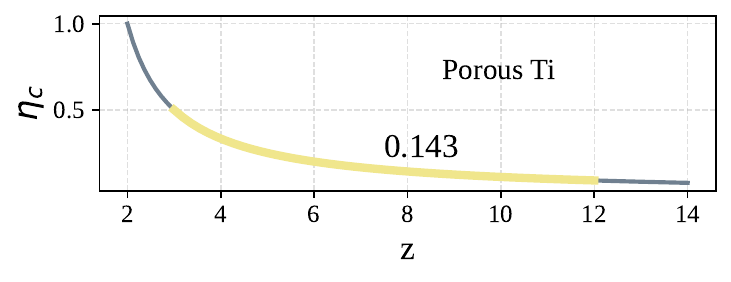}
    \caption{Percolation threshold $n_c=1/(z-1)$ in the Bethe-lattice approximation as a function of the effective coordination number $z$. The value $z=8$ used in the present calculations corresponds to $n_c\simeq0.143$. Here, $z$ is treated as an effective model parameter rather than as a directly measured coordination number of the scaffold pore network.}
    \label{fig:perc_threshold}
\end{figure}

\textbf{Connectivity function.}
An effective occupation variable $n_b(t)$ is introduced to describe the progressive development of connectivity within the bone phase:

\begin{equation}
n_b(t)= 
\frac{1}{
1+\dfrac{1-n_c}{n_c}
\exp[-k_p(t-t_p)]
},
\label{eq:nb}
\end{equation}
here, $n_c$ is the percolation threshold (Fig.~\ref{fig:perc_threshold}), $k_p$ is a rate parameter controlling the sharpness of the connectivity transition, the corresponding characteristic transition time is of the order of $k_p^{-1}$ and $t_p$ is the time at which he effective 
connectivity variable reaches the percolation threshold
\begin{equation}
n_b(t_p)=n_c.
\end{equation}

\textbf{Percolation function.}
The corresponding percolation function is defined as
\begin{equation}
P(t)=
\begin{cases}
0, & n_b(t)\le n_c,\\[6pt]
\left(
\dfrac{n_b(t)-n_c}{1-n_c}
\right)^{\beta},
& n_b(t)>n_c.
\end{cases}
\label{eq:perc}
\end{equation}
The variable $n_b(t)$ is an effective connectivity variable and should not be identified directly with the experimentally measured bone volume fraction.
The percolation exponent $\beta$ controls the nonlinear increase of the mechanical contribution after the connectivity threshold has been crossed. Varying $\beta$ over the considered range changes the curvature of the post-threshold response, but after re-optimization of the remaining model parameters the predicted Young's-modulus curves remain very similar. The resulting differences occur mainly between the experimentally sampled time points and cannot be reliably reliably resolved from the current sparse data set. Therefore, $\beta=1.6$ is retained as a representative fixed value and should not be interpreted as an independently identified critical exponent.

\subsubsection{H1: early percolation and tissue maturation}

The central assumption of this hypothesis is that the early formation of a connected bone network is followed by tissue maturation.
A mechanically connected bone network is assumed to begin forming at an early stage, approximately between 4 and 8 weeks after implantation.
At this stage, the newly formed tissue is still immature and has relatively low mechanical stiffness.
Within H1, early bone formation is assumed to establish connections along the available scaffold surfaces and through interconnected pore channels before the tissue reaches its mature state.

During the subsequent period, approximately from 8 to 24 weeks, further tissue ingrowth into the pore volume takes place, accompanied by gradual filling of the remaining void space.
By this stage, the percolating bone network is already largely formed, but its contribution to the effective Young's modulus of the biocomposite is still limited by the low maturity of the newly formed tissue.

The main increase in the effective Young's modulus is observed at a later stage, approximately between 24 and 52 weeks.
Within H1, this increase is associated primarily with maturation and the resulting stiffening of the already percolating bone network.
Thus, the formation of a percolating bone network and the development of its high mechanical effectiveness are treated as temporally separated processes.

The parameters $t_{p1}=4$ weeks and $k_{p1}=1.2~\mathrm{week}^{-1}$ are fixed rather than fitted.
They are chosen such that the percolation threshold is reached at approximately 4 weeks and the connectivity transition is largely completed by 8 weeks.
The subsequent increase in the mechanical response is therefore associated primarily, but not exclusively, with tissue maturation.
For these parameter values, $P(4)=0$, corresponding to the percolation threshold, $P(6)>0$ indicates the development of the connected cluster, and $P(8)\approx0.9$ indicates that the connectivity transition is nearly complete.

\textbf{The maturation-dependent mechanical effectiveness of the bone tissue} is represented by
\begin{equation}
    Q(t)=q_0+(1-q_0)\left[m(t)\right]^{\gamma}.
    \label{eq:Q}
\end{equation}
At $m=0$: $Q=q_0$, whereas $Q\rightarrow1$ as $m\rightarrow1$.
In H1, the parameter $q_0$ characterizes the  mechanical efficiency of the early connected bone network. 
A higher value of $q_0$ corresponds to a higher ability to transmit a part of its mechanical contribution before substantial tissue maturation has occurred. 
The exponent $\gamma$ controls the nonlinear behaviour of the maturity-to-mechanical-efficiency relation. For $\gamma\simeq1$, mechanical strengthening follows the maturation variable proportionally; for $\gamma>1$ it suppresses the contribution of intermediate maturity and shifts a larger increase in stiffness toward later stages.

The connected bone network is therefore formed relatively early, while its mechanical stiffness continues to increase as the newly formed tissue matures:
\begin{equation}
    \label{eq:S_1_short}
    S_1(t)=A \cdot
    \underbrace{B(t)}_{\text{filling}}
    \cdot \underbrace{P(t;k_{p1},t_{p1})}_{\text{percolation}}
    \cdot
    \underbrace{Q(t)}_{\text{maturation}} .
\end{equation}
The amplitude $A$ determines the asymptotic scale of the bone contribution to the mechanical function~$S$. Since~$B(t)\rightarrow1$, $P(t)\rightarrow1$ and $Q(t)\rightarrow1$ at $t \rightarrow \infty$, H1~gives $S_1(t)\rightarrow A$. Thus, $A E_{\mathrm{bone}}$ represents the asymptotic stiffness increment predicted by the model.

\subsubsection{H2: local bone contribution and late percolation}

According to the second hypothesis, bone tissue gradually grows into the pore space during the early stages after implantation, while the individual regions of newly formed tissue remain disconnected.
During the first 4 weeks, the process is dominated by the formation of immature bone tissue with a limited contribution to the macroscopic stiffness. 
Between 4 and 8 weeks, further tissue development and local strengthening occur.
This interpretation is consistent with previous in vivo observations of early bone formation in porous titanium implants \cite{Rubshtein2015,Taniguchi2016}.
At the intermediate stage, approximately from 8 to 24 weeks, bone ingrowth, thickening and maturation proceed simultaneously.
However, until a sufficient degree of pore filling and interconnection between individual bone regions is reached, their contribution to the effective Young's modulus of the biocomposite remains relatively~small.

Within H2, the system approaches the percolation threshold at approximately 24 weeks.
Subsequent connection of initially separated bone regions leads to the formation of a continuous network within the pore space.
The increase in the Young's modulus between 24 and 52 weeks therefore reflects the combined contributions of continued tissue development and the formation of a percolating network of sufficiently mature bone.

The mechanical contribution of newly formed bone is represented as the sum of two components:
\begin{equation}
   S_2(t) =
   \underbrace{A_l \cdot B(t) \cdot m(t)}_{\text{local bone contribution}} +
   \underbrace{A_c \cdot P(t;k_p,t_p)}_{\text{percolation contribution}} .
\end{equation}
The first term describes the mechanical contribution of locally formed bone through pore filling and tissue maturation, whereas the second term represents the additional contribution associated with the formation of a connected bone network.
The amplitudes $A_l$ and $A_c$ are empirical mechanical weighting factors that account for effects not explicitly resolved by the model, including local tissue stiffness, bone--titanium load transfer, and spatial heterogeneity.

\subsubsection{Parameters estimation}

The model parameters are determined by minimizing the unweighted least-squares objective
\begin{equation}
\mathcal{L}_{\mathrm{LS}}(\boldsymbol{\theta})
=
\sum_{i=1}^{N}
\left[
S_{\mathrm{exp}}(t_i)
-
S_{\mathrm{model}}(t_i;\boldsymbol{\theta})
\right]^2
\rightarrow \min.
\end{equation}
The fitted parameter sets are
\begin{align*}
\boldsymbol{\theta}_1 &= (A,\gamma,q_0) & \text{for H1},\\
\boldsymbol{\theta}_2 &= (A_l,A_c,k_p,t_p) & \text{for H2}.
\end{align*}

\section{Results}

\subsection{Results for $\phi=0.40$}

The first analysis was performed for the porosity scaffold $\phi=0.40$, for which the most detailed experimental and biological data are available. The initial porous-titanium modulus is taken as $E_{\mathrm{PTi}}=3.4$~GPa~\cite{Rubstein2012OsseointegrationOP,Rubshtein2015,Rubshtein2017}, within the uncertainty of the experimentally reported value. The Young’s modulus of mature cortical bone was taken as $E_{\mathrm{bone}}=18.2$~GPa, corresponding to the midpoint of the experimentally reported range of values for mature ovine cortical bone $(16.73 \pm 3.81 {-} 19.81 \pm 4.10 $ GPa)~\cite{VazquezSanz2023}. Some other experiments suggest values in a range $15 - 25$~GPa~\cite{ GRANT2014869}, that makes accepted value a good suggestion.  
The value of $E_{bone}$ is used only as a normalization scale in the definition of $S$ and should not be interpreted as the instantaneous Young's modulus of newly formed bone tissue at any stage of osseointegration.

\begin{table}[b]
\centering
\caption{Fixed and derived model quantities and fitted parameters for $\phi=0.40$.}
\setlength{\tabcolsep}{3.2pt}
\renewcommand{\arraystretch}{1.0}
\begin{tabular}{cccccccc}
\hline
$k_B$ & $0.1248$ & & & & & & \\
\hline
$B(4)$ & $0.3930$ &
$B(8)$ & $0.6316$ &
$B(16)$ & $0.8643$ &
$B(24)$ & $0.9500$ \\
$B(52)$ & $0.9985$ & & & & & & \\
\hline
\multicolumn{8}{c}{H1} \\
$A$ & $0.4162$ &
$\gamma$ & $4.3426$ &
$q_0$ & $0.1121$ & & \\
\hline
\multicolumn{8}{c}{H2} \\
$A_l$ & $0.0616$ &
$A_c$ & $0.1589$ &
$k_p$ & $0.1983$ &
$t_p$ & $17.1672$ \\
\hline
\end{tabular}
\label{tab:model_parameters}
\end{table}

\begin{figure*}[t]
    \centering
    \includegraphics[width=\textwidth]{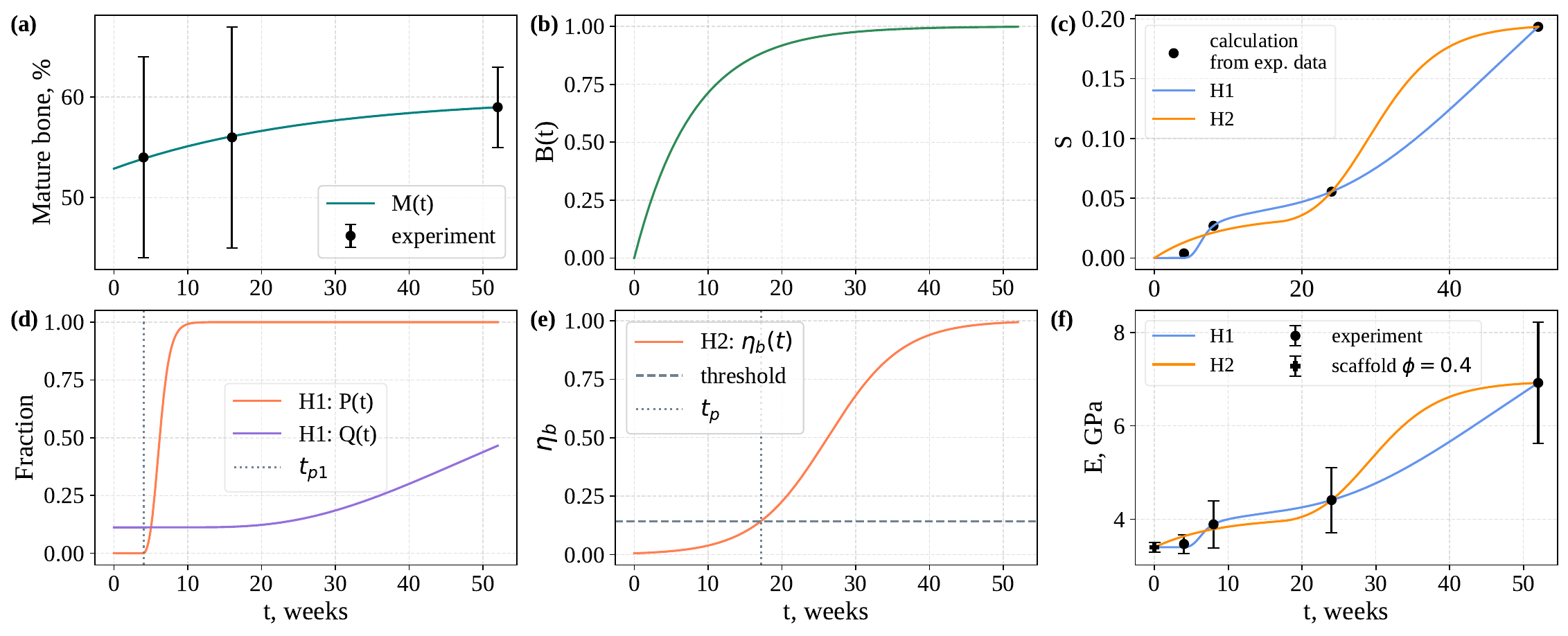}
    \caption{
Model components and mechanical properties for the scaffold with porosity $\phi=0.40$:
(a) bone-maturation kinetics $M(t)$, (b) phenomenological pore-filling envelope $B(t)$, (c) the effective mechanical function $S(t)$ obtained from the experimental data and predicted by H1 and H2,
(d) the fixed connectivity factor $P(t)$ and maturation-dependent mechanical effectiveness $Q(t)$ entering H1, (e) the effective bone-connectivity evolution in H2 and (f) the corresponding Young's modulus of the biocomposite.
Experimental Young's moduli are taken from~\cite{Rubshtein2017}.
}
    \label{fig:main_result}
\end{figure*}

The parameters of the fitted model are summarized in Table~\ref{tab:model_parameters}. The pore fill rate $k_B$ is fixed independently of the fit by the condition $B(24)=0.95$, as described above.
The main results are presented in the Fig.~\ref{fig:main_result}. Both hypotheses reproduce the increase in the effective Young's modulus during osseointegration, but explain this increase by different physical sequences. In H1, the percolation threshold is reached at approximately 4 weeks and the connectivity transition develops rapidly between 4 and 8 weeks. The subsequent increase is primarily associated with the maturation-dependent mechanical effectiveness $Q(t)$.~In H2, the early contribution remains local and relatively weak, whereas a later connectivity transition produces the dominant increase in stiffness.

For H2, the optimized threshold-crossing time is $t_p=17.17$~weeks. Thus, the fitted model places the percolation threshold crossing between the 16 and 24 week experimental time points rather than exactly at 24 weeks.

\subsubsection{Root mean square error}

The agreement between the model and experiment is quantified using the root-mean-square error,
\begin{equation}
\mathrm{RMSE}_S = \sqrt{
\frac{1}{N} \sum_{i=1}^{N}
\left[ S_{\mathrm{exp}}(t_i)
- S_{\mathrm{model}}(t_i)
\right]^2},
\end{equation}
where $N=4$ is the number of experimental time points. The value calculated for titanium scaffold itself is taken as $S(t=0)$ and is a reference condition, excluded from the count of independent fitting information.
Since
\begin{equation}
E_{\mathrm{model}}(t) = E_{\mathrm{PTi}} + E_{\mathrm{bone}}S_{\mathrm{model}}(t),
\end{equation}
the corresponding error expressed in units of Young's modulus is
\begin{equation}
\mathrm{RMSE}_E = E_{\mathrm{bone}} \cdot \mathrm{RMSE}_S.
\end{equation}

\begin{table}[b]
\centering
\caption{Root mean square errors for hypotheses H1 and H2.}
\begin{tabular*}{\columnwidth}{@{\extracolsep{\fill}}lcc}
\hline
Hypothesis & $\mathrm{RMSE}_S$ & $\mathrm{RMSE}_E$, GPa \\
\hline
H1 & $1.923\times10^{-3}$ & $0.0350$ \\
H2 & $5.392\times10^{-3}$ & $0.0981$ \\
\hline
\end{tabular*}
\label{tab:rmse}
\end{table}

The values for RMSE are presented in the Table~\ref{tab:rmse}. 
 One can see, that the residual error of H1 is approximately three times smaller. It is important to highlight that H1 achieves this better agreement using three fitted parameters in comparison with four  parameters in H2.
Given the small number of experimental points, this comparison is used as a descriptive measure of model accuracy rather than as a formal statistical criterion for model selection.

\subsubsection{Uncertainty in the interspecies time scale}
\label{subsubsec:time_scaling_for_other_animals}

Allowing the time-scale factor $\lambda$ to vary exposes the limited identifiability resulting due to the small number of experimental points and correlations between model parameters.
In H2 introducing $\lambda$ increases the number of adjustable parameters to five, that is equal to the number of experimental time points. The fit therefore does not provide enough independent information to constrain the maturation time scale reliably. 
In H1 four parameters are varied, but $\lambda$ remains strongly correlated with the maturation exponent $\gamma$: changes in the time scale of $m(\lambda t)$ can be partially compensated by changes in the nonlinear transformation $[m(\lambda t)]^{\gamma}$.

\begin{figure}
    \centering
    \includegraphics[width=0.99\columnwidth]{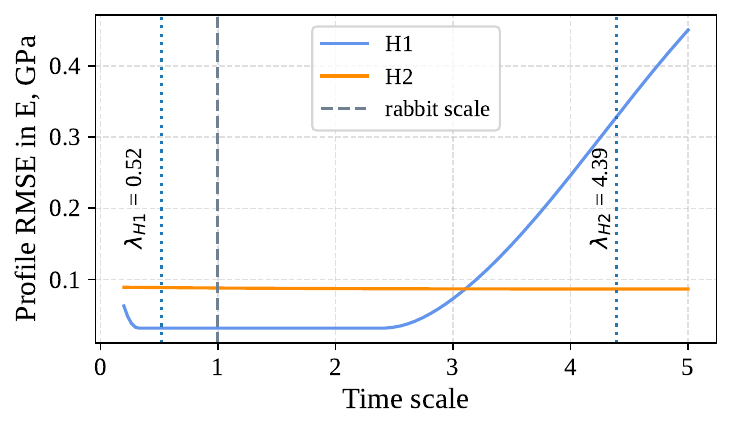}
    \caption{
Profile RMSE as a function of the time-scale factor $\lambda$.
For each fixed $\lambda$, the remaining model parameters were re-optimized.
The broad low-error regions indicate weak practical identifiability of the interspecies time-scale factor from the available data.
}
    \label{fig:rmse_profiling}
\end{figure}

To examine this dependence, a profile-error analysis was performed. 
All remaining model parameters were re-optimized for each fixed value of $\lambda$ in the interval $\lambda\in[0.02,5]$. 
The resulting profile RMSE curves are shown in Fig.~\ref{fig:rmse_profiling}, and their minima are summarized in Table~\ref{tab:rmse_profile}.
For both hypotheses, substantial variations in the maturation time scale can be compensated by re-optimization of the remaining model parameters with only minor changes in the fitting error. Therefore, the available mechanical data do not independently constrain the interspecies maturation time-scale factor. A unit time-scale factor, $\lambda=1$, was consequently retained as the simplest reference assumption for the present analysis. This choice should not be interpreted as evidence that rabbit and sheep maturation kinetics occur on identical time scales.

\begin{table}[b]
\centering
\caption{Profile-error minima obtained after re-optimization of the remaining model parameters.}
\setlength{\tabcolsep}{5pt}
\renewcommand{\arraystretch}{1.05}
\begin{tabular*}{\columnwidth}{@{\extracolsep{\fill}}cccc}
\hline
 & $\min \mathrm{RMSE}_S$ & $\min \mathrm{RMSE}_E$, GPa & $\lambda_{\mathrm{prof}}^{\min}$ \\
\hline
H1 & $1.720\times10^{-3}$ & $0.0313$ & $0.5221$ \\
H2 & $4.747\times10^{-3}$ & $0.0864$ & $4.3879$ \\
\hline
\end{tabular*}
\label{tab:rmse_profile}
\end{table}

\subsubsection{Comparison with independent bone-strength data}

Rubshtein~\textit{et al.}~\cite{Rubstein2012OsseointegrationOP} reported an additional time-dependent mechanical characteristic of the biological phase - the relative ultimate tensile strength of newly formed bone tissue, $\sigma_{\mathrm{NBT}}^{\mathrm{rel}}(t)$. This quantity characterizes the mechanical development of newly formed bone and was associated primarily with bone formation in the peripheral pores of the implant.
The relative tensile strength is not identical to the mechanical-effectiveness function $Q(t)$ introduced in Eq.\ref{eq:Q}. The quantity $\sigma_{\mathrm{NBT}}^{\mathrm{rel}}$ is a tissue-level strength characteristic associated with newly formed bone in the peripheral region, whereas $Q(t)$ represents the effectiveness with which the connected bone phase contributes to the macroscopic stiffness of the entire biocomposite. Nevertheless, the physical ideas behind these parameters are similar and the comparison is intended to assess similarity in their temporal evolution rather than equality of the two mechanical quantities.

\begin{figure}
    \centering
    \includegraphics[width=\linewidth]
        {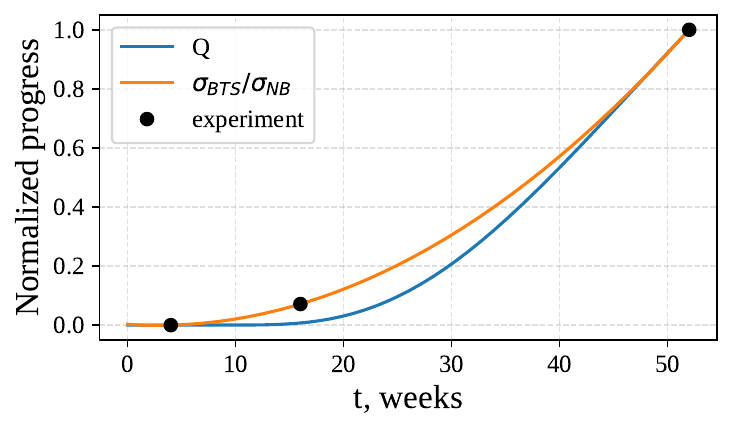}
   \caption{
Comparison of the H1 maturation-dependent mechanical-effectiveness factor $Q(t)$ with the independent relative tensile-strength data $\sigma_{\mathrm{NBT}}^{\mathrm{rel}}$ reported in Ref.~\cite{Rubshtein2015}.
The quantities are normalized by their respective changes between 4 and 52 weeks.
}
    \label{fig:sigma_sigma}
\end{figure}

Rubshtein~\textit{et al.}~\cite{Rubstein2012OsseointegrationOP} demonstrated a direct proportionality between the Young's modulus of newly formed bone tissue and its relative tensile strength,
$E_{\mathrm{NBT}}(t)\propto\sigma_{\mathrm{NBT}}^{\mathrm{rel}}(t)$.
In H1 a conceptually similar role is assigned to $Q(t)$, which controls the maturation-dependent contribution of the connected bone phase to the effective stiffness of the composite.
To compare only the temporal evolution of these characteristics, both quantities were normalized as
\begin{equation}
X_{\mathrm{prog}}(t) =
\frac{X(t)-X(4)}
{X(52)-X(4)},
\end{equation}
where $X$ denotes either $Q$ or $\sigma_{\mathrm{NBT}}^{\mathrm{rel}}$.
After normalization, a substantially larger increase was observed from the intermediate time point toward 52 weeks. At week 16 the normalized progress is approximately $0.72\%$ for $Q$ and $7.14\%$ for $\sigma_{\mathrm{NBT}}^{\mathrm{rel}}$.

Therefore, the relative tensile strength increases earlier than the macroscopic mechanical-effectiveness factor $Q(t)$ in this comparison. This difference is consistent with local strengthening of the newly formed bone prior to the development of its full mechanical contribution to the stiffness of the biocomposite. Because only three experimental strength values are available and the short-time estimates have methodological limitations, this comparison is interpreted as qualitative support for H1 rather than as an independent validation.

\subsubsection{Rate of mechanical evolution}
\begin{figure}[t!]
    \centering
    \includegraphics[width=0.95\linewidth]{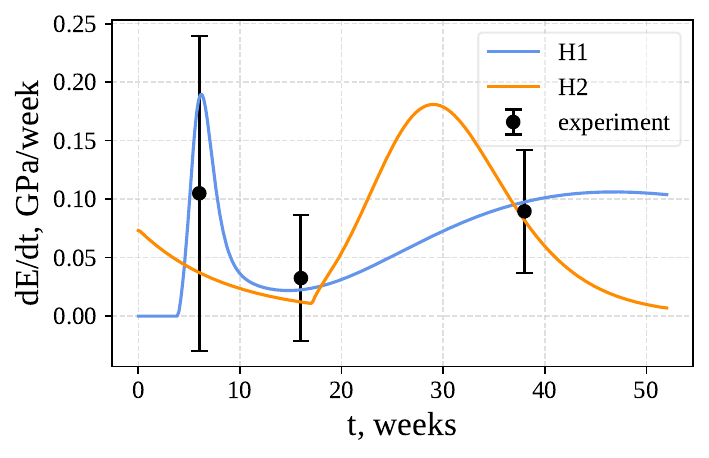}
    \caption{Rate of change of the effective Young's modulus predicted by H1 and H2. Experimental symbols represent interval-averaged rates obtained from consecutive measurements.}
    \label{fig:rate_of_mech_props_changes}
\end{figure}

To visualize the characteristic time scales predicted by the two hypotheses, the rate of change of the effective Young's modulus was considered:
\begin{equation}
    v_E(t)=\frac{dE_{\mathrm{model}}}{dt}.
\end{equation}
For the experimental data, only the interval-averaged rates can be estimated because the measurements are available at five discrete time points. Differentiation strongly amplifies experimental uncertainty, and therefore the corresponding values should be interpreted only qualitatively.

The two hypotheses predict qualitatively different rate profiles. H1 shows an early narrow increase associated with the connectivity transition, followed by a broader late-time contribution due to maturation. In contrast, H2 predicts its main rate maximum at a substantially later time, reflecting the delayed formation of a  connected bone network.
The experimental interval-averaged rates are compatible with the presence of both early and late changes, but their uncertainties and sparse temporal sampling are insufficient to determine the transition time independently. The rate analysis therefore supports the interpretation of the fitted models but is not used as an independent criterion for selecting between H1 and H2.

\par\vspace{2\baselineskip}

Taken together, the results for $\phi=0.40$ prefers H1 over H2. H1 reproduces the experimental Young's modulus with an approximately three times lower RMSE while using fewer fitted parameters, and its temporal structure is consistent with an early connectivity transition followed by a slower maturation-controlled increase in stiffness. H2 can also reproduce the overall increase in $E(t)$, but requires the major mechanical transition to occur substantially later. 
The profile analysis further shows that the interspecies time-scale factor $\lambda$ is not independently identifiable from the available data; therefore, the preference for H1 is based on the quality and temporal structure of the fit rather than on the fitted value of $\lambda$. Thus, within the present model and dataset, H1 provides the more consistent description of the mechanical evolution of the biocomposite.

\subsection{Application to scaffolds with different porosities}

After analysing the scaffold with $\phi=0.40$, the same modelling framework was applied to the experimental data for $\phi=0.30$ and $\phi=0.50$ reported in Ref.~\cite{Rubshtein2017}. The normalized maturation kinetics $m(t)$ and the fixed parameters defining the pore-filling envelope were kept unchanged for all three porosities. For H1, the fixed connectivity parameters were also retained, whereas the porosity-dependent mechanical parameters were re-optimized. For H2, the corresponding local and connectivity parameters were fitted independently for each porosity.

This comparison is not an independent validation of the fitted parameter values. Rather, it tests whether the mechanical evolution of scaffolds with substantially different porosities can be described using the same underlying maturation kinetics and pore-filling function, with the effect of scaffold structure represented through the porosity-dependent mechanical parameters of H1 and H2.

\subsubsection{Porosity dependence in H1}

The fitted parameters for H1 are listed in Table~\ref{tab:H1_porosity}. The largest value of $\gamma$ is obtained for the intermediate porosity: $\phi=0.40$. However, the shape of $Q(t)$ is determined  by both $\gamma$ and $q_0$, and therefore these parameters should not be interpreted separately. Their combined fitted values produce the most delayed increase in mechanical effectiveness for the $\phi=0.40$ scaffold.

\begin{table}[b]
\centering
\caption{Fitted parameters and RMSE for hypothesis H1 at different scaffold porosities.}
\setlength{\tabcolsep}{5pt}
\renewcommand{\arraystretch}{1.05}
\begin{tabular*}{\columnwidth}{@{\extracolsep{\fill}}ccccc}
\hline
$\phi$ & $A$ & $\gamma$ & $q_0$ & $\mathrm{RMSE}_E$, GPa \\
\hline
0.30 & 0.3065 & 1.062 & 0.4039 & $4.06\times10^{-7}$ \\
0.40 & 0.4162 & 4.343 & 0.1121 & 0.0350 \\
0.50 & 0.0802 & 2.075 & 0.1187 & $1.67\times10^{-7}$ \\
\hline
\end{tabular*}
\label{tab:H1_porosity}
\end{table}

At 24 weeks, the fitted mechanical-effectiveness factors follow the ordering
\begin{equation}
    Q_{0.30}>Q_{0.50}>Q_{0.40}.
\end{equation}
The porosity dependence of $Q(t)$ is qualitatively consistent with independent measurements of the mineral composition of newly formed bone reported by Rubshtein \textit{et al.}~\cite{Rubshtein2017}. 
The same nominal ordering is present in the Ca/P ratios measured in the central scaffold pores at 24 weeks. Rubshtein \textit{et al.} also identified the $\phi=0.30$ scaffold as providing the most favourable conditions for mature-bone formation in the inner scaffold volume during this period.

This correspondence should not be interpreted as an identification of $Q(t)$ with tissue maturity or mineralization. The maturation function $m(t)$ is identical for all three porosities in the present model, whereas $Q(t)$ describes how this maturation is expressed in the effective mechanical response of the connected bone network. The Ca/P data therefore provided an independent qualitative consistency check on the porosity dependence of this mechanical mapping. From the reported Ca/P data, the values at 52 weeks in the central pores are close within their experimental uncertainties, and no persistent one-to-one correspondence with the ordering of $Q(t)$ is implied.

H1 reproduces the experimental Young's-modulus data for all three porosities. The extremely small residual errors obtained for $\phi=0.30$ and $\phi=0.50$ should not be interpreted as correspondingly high predictive accuracy. Each data set contains only five time points, while three H1 parameters are independently optimized for each porosity. These residuals therefore demonstrate that the functional form is capable of reproducing the observed temporal dependence, but do not establish its predictive uncertainty.

\subsubsection{Porosity dependence in H2}

\begin{figure}[t]
    \centering
    \includegraphics[width=\linewidth]{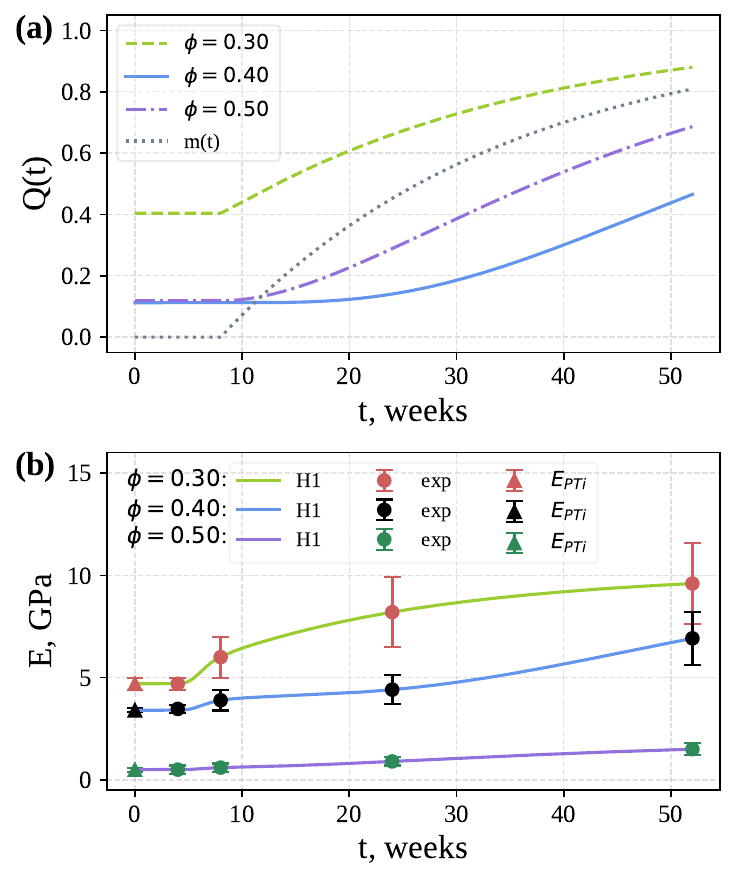}
    \caption{
Application of H1 to scaffolds with porosities
$\phi=0.30$, $0.40$ and $0.50$ using the same normalized maturation kinetics $m(t)$:
(a) fitted maturation-dependent mechanical-efficiency functions $Q(t)$,
(b) experimental Young's moduli~\cite{Rubshtein2017} and the corresponding H1 predictions.
}
    \label{fig:H1_all}
\end{figure}

\begin{table}[b]
\centering
\caption{Fitted parameters and RMSE for hypothesis H2 at different scaffold porosities.}
\setlength{\tabcolsep}{4pt}
\renewcommand{\arraystretch}{1.05}
\begin{tabular*}{\columnwidth}{@{\extracolsep{\fill}}cccccc}
\hline
$\phi$ & $A_l$ & $A_c$ & $k_p$, week$^{-1}$ & $t_p$, weeks & $\mathrm{RMSE}_E$, GPa \\
\hline
0.30 & 0.1502 & 0.1807 & 0.4294 & 16.96 & 0.3395 \\
0.40 & 0.0616 & 0.1589 & 0.1983 & 17.17 & 0.0981 \\
0.50 & 0.0301 & 0.1428 & 0.0717 & 26.29 & 0.0895 \\
\hline
\end{tabular*}
\label{tab:H2_porosity}
\end{table}

The fitted H2 parameters, presented in the Table \ref{tab:H2_porosity}, show a clear porosity dependence of the connectivity kinetics. The transition rate $k_p$ decreases monotonically from $0.4294$ to $0.0717~\mathrm{week}^{-1}$. The threshold-crossing time $t_p$ remains close to 17 weeks for $\phi=0.30$ and $\phi=0.40$, but increases to approximately 26 weeks for $\phi=0.50$.
In other words, the high-porosity scaffold therefore requires a substantially slower and later connectivity transition. This result is qualitatively compatible with the distinct pore architecture reported for the $\phi=0.50$ scaffold and with its late increase in Young's modulus. However, the mechanical data alone do not determine the spatial mechanism responsible for this delayed connectivity, and the fitted $t_p$ should not be used as a direct measure of bone ingrowth.
The fitted amplitude $A_c$ varies comparatively little between the three porosities, whereas $A_l$ decreases strongly with increasing porosity. Within these fits, the porosity dependence of H2 is therefore represented primarily through the amplitude of the local bone contribution and through the connectivity kinetics, rather than through a large variation in the amplitude of the bone connected network contribution. With only three porosity values, no continuous functional dependence of these parameters on $\phi$ can be dedrived.

\par\vspace{2\baselineskip}

For all three scaffold porosities H1 gives a smaller residual error than H2. The difference is particularly evident for $\phi=0.30$ and $\phi=0.50$, while H1 also reduces the RMSE by approximately a factor of three for $\phi=0.40$. Since the parameters are re-fitted independently for each porosity and only five experimental time points are available, this comparison is not treated as a formal statistical model-selection test. Nevertheless, the systematic reduction in residual error, obtained with fewer fitted parameters, supports the early-connectivity/late-maturation scenario of H1 as the more consistent description of the available mechanical data.

When the pore-filling kinetics is constrained by the experimental observation of near-complete filling by 8 weeks, H1 remains consistent with the measured Young's-modulus evolution, whereas the agreement of H2 becomes~weaker.

\subsubsection{Predicted strain evolution under constant stress}

\begin{figure}
    \centering
    \includegraphics[width=\linewidth]{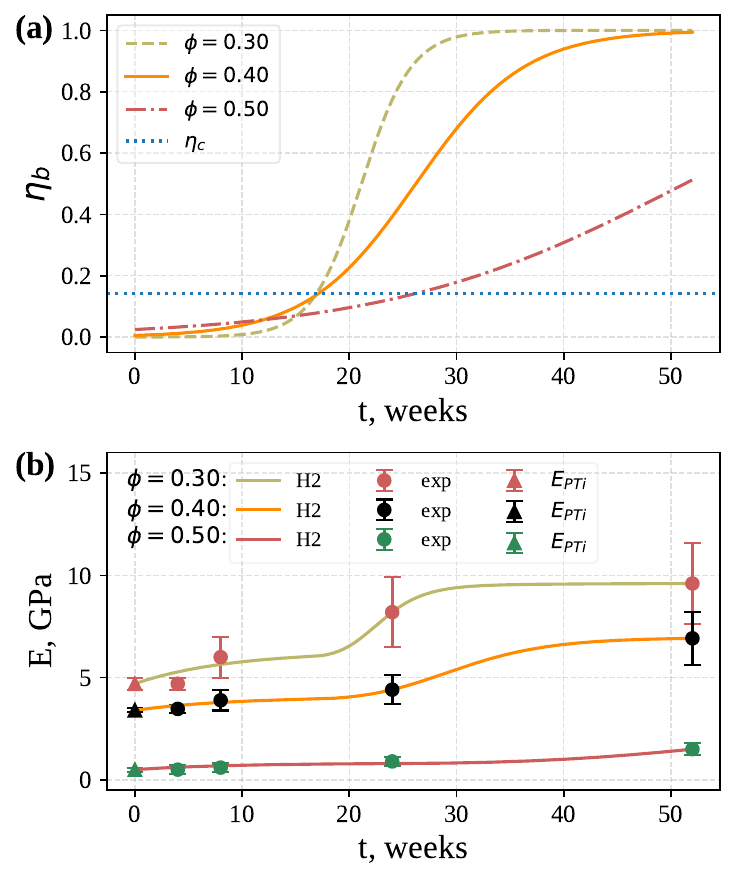}
    \caption{
Application of H2 to scaffolds with porosities
$\phi=0.30$, $0.40$, and $0.50$ using the same normalized maturation kinetics $m(t)$:
(a) connectivity function $\eta_b(t)$.
(b) experimental Young's moduli~\cite{Rubshtein2017} and the corresponding H2 predictions.
}
    \label{fig:H2_all}
\end{figure}

As a direct mechanical consequence of the evolving Young's modulus, the model predicts a reduction in elastic strain under a constant applied stress. Within the linear-elastic approximation,
\begin{equation}
    \varepsilon(t)=\frac{\sigma_0}{E(t)},
\end{equation}
where $\sigma_0$ is a constant uniaxial stress and $\varepsilon(t)$ is the corresponding elastic strain. Consequently,
\begin{equation}
    \frac{\varepsilon(t)}{\varepsilon(0)}   =
    \frac{E(0)}{E(t)}.
\end{equation}

\begin{figure}
    \centering
    \includegraphics[width=\linewidth]{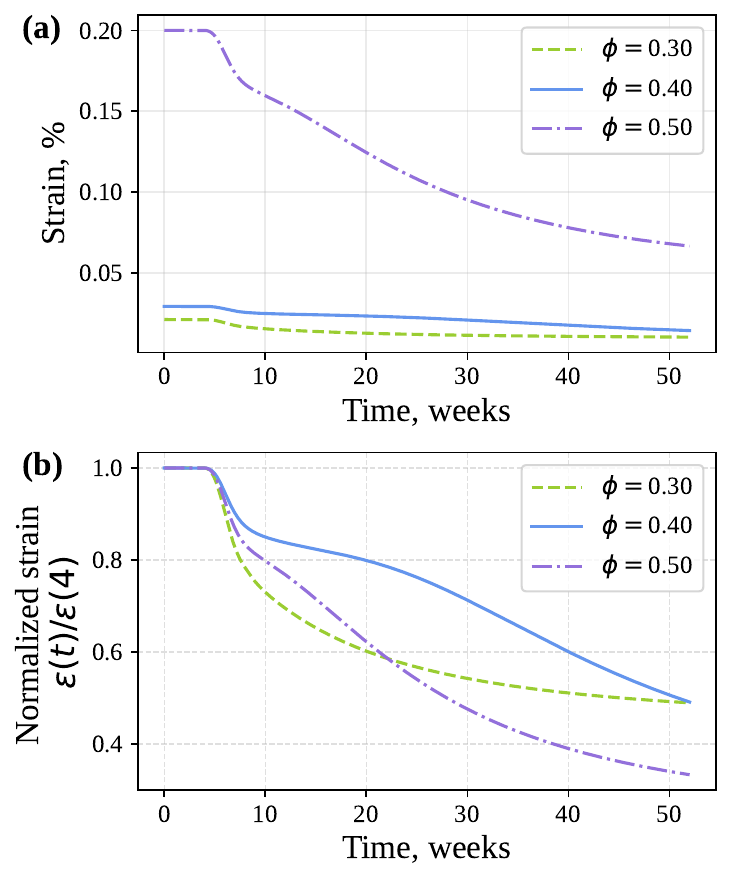}
    \caption{
Predicted elastic strain under a constant uniaxial stress $\sigma_0=1$~MPa using the H1 Young's-modulus evolution:
(a) absolute strain,
(b) strain normalized by its initial value,
$\varepsilon(t)/\varepsilon(0)=E(0)/E(t)$.
The calculation assumes a linear-elastic response.
}
    \label{fig:strain_two_panels}
\end{figure}

Figure~\ref{fig:strain_two_panels} shows the H1 prediction for $\sigma_0=1$~MPa. The absolute strain is the largest for the $\phi=0.50$ scaffold because of its substantially lower effective modulus. All three scaffolds show a progressive reduction in strain as the effective Young's modulus increases during osseointegration.

The normalized strain emphasizes the fractional change in effective stiffness relative to the initial scaffold state. By 52 weeks, the $\phi=0.30$ and $\phi=0.40$ scaffolds retain approximately one half of their initial elastic strain under the same applied stress, whereas the $\phi=0.50$ scaffold retains approximately one third. Equivalently, the effective Young's modulus of the $\phi=0.50$ scaffold increases by the largest factor relative to its own initial value. This does not make the high-porosity scaffold stiffer than the lower-porosity scaffolds: it remains the most compliant in absolute terms throughout the considered time interval.

\par\vspace{2\baselineskip}

Overall, the mechanical data for all three porosities can be described within H1 using a common pore-filling function and a common maturation kinetics $m(t)$, without introducing porosity-specific maturation time scales. Instead, the effect of porosity is represented through the mechanical effectiveness of the maturing bone phase. At intermediate times, the fitted ordering of $Q(t)$ is qualitatively consistent with the independent Ca/P measurements in the inner scaffold volume, while H1 provides a systematically better description of the Young's-modulus evolution than H2. 
The strain calculation shows that increasing scaffold porosity is associated with a larger absolute strain but also with a stronger relative reduction in strain during osseointegration.

\section{Conclusions}

The two hypotheses considered in this work assign different physical origins to the late increase in the Young's modulus of the porous titanium--bone biocomposite.
H1 assumes that the main connectivity transition of the bone phase occurs at an earlier stage, while the subsequent increase in stiffness is associated primarily with maturation and mechanical strengthening of the already connected tissue.
In contrast, in H2, the late mechanical reinforcement is attributed mainly to the delayed formation of a connected bone network. 

Based on the available experimental data, H1 provides a consistently better description of the temporal evolution of the Young's modulus than H2. 
H1 gives a lower fitting error using fewer adjustable parameters and predicts an early increase in $dE/dt$ followed by a broader long-term strengthening contribution. H2, in turn, shifts the dominant rate maximum to substantially later times. 
Although the sparse experimental sampling does not allow the connectivity-transition time to be determined independently, the lower fitting error of H1, obtained with fewer adjustable parameters, favours the early-connectivity scenario in the present model. The rate analysis illustrates the different temporal behaviour, predicted by the two hypotheses, but does not provide an independent criterion for model selection. Within H1 the long-term increase in the effective stiffness of the biocomposite is mainly attributed to tissue maturation and the progressive increase in the mechanical effectiveness of the connected bone network.

The application of the same normalized maturation kinetics to scaffolds with porosities $\phi=0.30$, $0.40$ and $0.50$ showed that the different experimental dependences $E(t)$ can be reproduced through porosity-dependent mechanical parameters. In particular, the fitted maturity-to-mechanical-effectiveness relation for $\phi=0.40$ shows the most delayed increase among the three porosities at intermediate times. This ordering is qualitatively consistent with the lower Ca/P ratio measured experimentally in the central pores of the $\phi=0.40$ scaffold at 24 weeks~\cite{Rubshtein2017}. At the same time, this result reveals an important limitation of the present formulation: because the same maturation function $m(t)$ is imposed for all porosities, the fitted mechanical parameters may partially absorb porosity-dependent differences in maturation kinetics that are not explicitly resolved by the model.

Profile-error analysis showed that the interspecies maturation time-scale parameter $\lambda$ cannot be independently identified from the available mechanical data. A broad range of $\lambda$ values produces nearly identical fitting errors after re-optimization of the remaining parameters. Therefore, $\lambda$ was fixed at $\lambda=1$ as the simplest reference assumption. Changes in the maturation time scale can be compensated primarily by the effective exponent $\gamma$ with additional compensation by the remaining fitted parameters. Thus, $\gamma$ should be interpreted as an effective parameter, which controls the the time dependence of the maturation contribution rather than as an independently identifiable biological exponent.

The present model is purposely simplified. It does not resolve the spatial distribution of newly formed bone, local pore geometry, mechanoregulation, vascularization or cell migration. Instead, these processes are represented through effective variables, describing pore filling, network connectivity and tissue maturation. This reduced description makes it possible to separate and test the mechanical roles of connectivity and maturation using the available time-dependent Young's-modulus data. A natural next step is to incorporate these effective mechanisms into a spatially resolved mechanobiological framework in which local scaffold geometry, stress and strain fields, tissue growth, connectivity and maturation evolve simultaneously.

\appendix
\section{Parameter sensitivity analysis $k_B$}
\label{App_kB_sens}

The central comparison between H1 and H2 is insensitive to this choice: H1 retains the lower residual error for all three porosities, whereas H2 shows a moderate increase in residual error as faster pore filling is imposed, see the Tables \ref{tab:rmse_kb095} and \ref{tab:rmse_kb099}.

For both pore-filling conditions, H1 retains a lower residual error than H2 for all three scaffold porosities. The central comparison between the two hypotheses is therefore insensitive to whether near-complete scaffold-wide filling at 24 weeks is
represented by $B(24)=0.95$ or $B(24)=0.99$.

\begin{table}[h!]
\centering
\caption{Root-mean-square errors for H1 and H2 obtained with
$B(24)=0.95$, corresponding to $k_B=0.1248~\mathrm{week}^{-1}$.}
\label{tab:rmse_kb095}
\setlength{\tabcolsep}{2.8pt}
\renewcommand{\arraystretch}{1.05}
\begin{tabular}{ccccc}
\hline
$\phi$
& $\mathrm{RMSE}_{S}^{\mathrm{H1}}$
& $\mathrm{RMSE}_{S}^{\mathrm{H2}}$
& $\mathrm{RMSE}_{E}^{\mathrm{H1}}$, GPa
& $\mathrm{RMSE}_{E}^{\mathrm{H2}}$, GPa \\
\hline
0.30
& $2.09\times10^{-8}$
& $1.54\times10^{-2}$
& $4.59\times10^{-7}$
& $0.340$ \\

0.40
& $1.59\times10^{-3}$
& $4.46\times10^{-3}$
& $0.0350$
& $0.0981$ \\

0.50
& $1.04\times10^{-7}$
& $4.07\times10^{-3}$
& $2.29\times10^{-6}$
& $0.0895$ \\
\hline
\end{tabular}
\end{table}

\begin{table}[h]
\centering
\caption{Root-mean-square errors for H1 and H2 obtained with
$B(24)=0.99$, corresponding to $k_B=0.1919~\mathrm{week}^{-1}$.}
\label{tab:rmse_kb099}
\setlength{\tabcolsep}{2.8pt}
\renewcommand{\arraystretch}{1.05}
\begin{tabular}{ccccc}
\hline
$\phi$
& $\mathrm{RMSE}_{S}^{\mathrm{H1}}$
& $\mathrm{RMSE}_{S}^{\mathrm{H2}}$
& $\mathrm{RMSE}_{E}^{\mathrm{H1}}$, GPa
& $\mathrm{RMSE}_{E}^{\mathrm{H2}}$, GPa \\
\hline
0.30
& $1.50\times10^{-5}$
& $1.65\times10^{-2}$
& $3.31\times10^{-4}$
& $0.363$ \\

0.40
& $1.59\times10^{-3}$
& $4.89\times10^{-3}$
& $0.0350$
& $0.108$ \\

0.50
& $1.07\times10^{-8}$
& $4.91\times10^{-3}$
& $2.35\times10^{-7}$
& $0.108$ \\
\hline
\end{tabular}
\end{table}

\section{Parameter sensitivity $z$}
\label{App_sens_z}

Variation of the effective coordination number over the range $3\le z\le12$ changes the fitted connectivity parameters but leaves the residual mechanical error essentially stable, see the Tables \ref{tab:z_sensitivity_H1} and \ref{tab:z_sensitivity_H2}. This indicates that the available Young's-modulus data do not independently constrain $z$; changes in the percolation threshold can be compensated by re-optimization of the connectivity kinetics.

The sensitivity analysis showed that the fitting quality becomes essentially insensitive to the effective coordination number for \(z\gtrsim5\). Therefore, \(z=8\) was retained as a representative fixed value for the subsequent calculations.

\begin{table}[h]
\centering
\caption{Sensitivity of the H1 fit to the effective coordination
number $z$ for $B(24)=0.95$.}
\label{tab:z_sensitivity_H1}
\setlength{\tabcolsep}{3.2pt}
\renewcommand{\arraystretch}{1.05}
\begin{tabular}{cccccc}
\hline
$z$ & $\phi$ & $A$ & $\gamma$ & $q_0$
& $\mathrm{RMSE}_E$ (GPa) \\
\hline
3  & 0.30 & 0.3060 & 1.000 & 0.3804 & $3.31\times10^{-3}$ \\
3  & 0.40 & 0.3940 & 3.998 & 0.1111 & 0.0350 \\
3  & 0.50 & 0.07976 & 2.024 & 0.1120 & $1.26\times10^{-7}$ \\
\hline
5  & 0.30 & 0.3059 & 1.017 & 0.3895 & $1.02\times10^{-5}$ \\
5  & 0.40 & 0.4020 & 4.125 & 0.1117 & 0.0350 \\
5  & 0.50 & 0.07993 & 2.044 & 0.1147 & $1.43\times10^{-7}$ \\
\hline
8  & 0.30 & 0.3065 & 1.062 & 0.4039 & $4.06\times10^{-7}$ \\
8  & 0.40 & 0.4162 & 4.343 & 0.1121 & 0.0350 \\
8  & 0.50 & 0.08020 & 2.075 & 0.1187 & $1.67\times10^{-7}$ \\
\hline
10 & 0.30 & 0.3069 & 1.094 & 0.4134 & $3.57\times10^{-9}$ \\
10 & 0.40 & 0.4277 & 4.510 & 0.1118 & 0.0350 \\
10 & 0.50 & 0.08039 & 2.096 & 0.1214 & $1.82\times10^{-7}$ \\
\hline
12 & 0.30 & 0.3074 & 1.129 & 0.4230 & $1.05\times10^{-6}$ \\
12 & 0.40 & 0.4413 & 4.701 & 0.1111 & 0.0350 \\
12 & 0.50 & 0.08058 & 2.118 & 0.1241 & $3.12\times10^{-7}$ \\
\hline
\end{tabular}
\end{table}

\begin{table}[h]
\centering
\caption{Sensitivity of the H2 fit to the effective coordination
number $z$ for $B(24)=0.95$.}
\label{tab:z_sensitivity_H2}
\setlength{\tabcolsep}{2.8pt}
\renewcommand{\arraystretch}{1.05}
\begin{tabular}{ccccccc}
\hline
$z$ & $\phi$ & $A_l$ & $A_c$
& $k_p$ & $t_p$
& $\mathrm{RMSE}_E$ \\
& & & & (week$^{-1}$) & (weeks) & (GPa) \\
\hline
3  & 0.30 & 0.2813 & 0.1840 & 0.0620 & 24.16 & 0.6924 \\
3  & 0.40 & 0.0877 & 0.1931 & 0.0838 & 24.07 & 0.1552 \\
3  & 0.50 & 0.0301 & 0.0997 & 0.0504 & 28.01 & 0.0895 \\
\hline
5  & 0.30 & 0.1502 & 0.1807 & 0.4477 & 18.42 & 0.3395 \\
5  & 0.40 & 0.0616 & 0.1572 & 0.3430 & 21.15 & 0.0981 \\
5  & 0.50 & 0.0301 & 0.1223 & 0.0615 & 27.11 & 0.0895 \\
\hline
8  & 0.30 & 0.1502 & 0.1807 & 0.4294 & 16.96 & 0.3395 \\
8  & 0.40 & 0.0616 & 0.1589 & 0.1983 & 17.17 & 0.0981 \\
8  & 0.50 & 0.0301 & 0.1428 & 0.0717 & 26.29 & 0.0895 \\
\hline
10 & 0.30 & 0.1502 & 0.1807 & 0.4821 & 17.23 & 0.3395 \\
10 & 0.40 & 0.0616 & 0.1580 & 0.2253 & 17.11 & 0.0981 \\
10 & 0.50 & 0.0301 & 0.1525 & 0.0765 & 25.90 & 0.0895 \\
\hline
12 & 0.30 & 0.1502 & 0.1807 & 0.4672 & 16.60 & 0.3395 \\
12 & 0.40 & 0.0616 & 0.1573 & 0.2761 & 17.79 & 0.0981 \\
12 & 0.50 & 0.0301 & 0.1604 & 0.0804 & 25.58 & 0.0895 \\
\hline
\end{tabular}
\end{table}

\section{}
\label{App_sins_beta}

The sensitivity to the percolation exponent $\beta$ was examined by fixing $\beta$ in the range $1.0$--$2.0$ and re-optimizing the remaining model parameters. In H1 variations of $\beta$ are efficiently compensated by smooth changes in the fitted mechanical parameters, and the residual error remains essentially unchanged over the investigated range. The available mechanical data therefore do not independently constrain $\beta$ within H1.

For H2, the sensitivity is more porosity dependent. For $\phi=0.50$, the same fitting error is obtained throughout the investigated range, while $A_c$, $k_p$, and $t_p$ vary systematically, indicating strong parameter compensation. For $\phi=0.30$ two groups of fitted solutions are obtained, with a transition to a lower-error branch at $\beta=1.4$. Within each branch, however, further variation of $\beta$ produces essentially no change in the fitting error. 
For $\phi=0.30$ at $\beta=1.0$ and $1.2$, the H2 optimization converges to boundary solutions, with $A_c$ reaching its upper bound and $t_p$ its lower bound. The same behaviour is observed, when the parameter bounds are varied, indicating that these solutions reflect poor parameter identifiability rather than the specific choice of constraints.

Thus, the sparse mechanical data constrain combinations of the percolation parameters more strongly than the exponent $\beta$ itself.

\begin{table}
\centering
\caption{Sensitivity of the fitted H1 parameters to the percolation exponent $\beta$ for $z=8$ and $k_B=0.1248~\mathrm{week}^{-1}$.}
\label{tab:beta_H1}
\scriptsize
\setlength{\tabcolsep}{4pt}
\renewcommand{\arraystretch}{1.05}
\begin{tabular}{cccccc}
\hline
$\phi$ & $\beta$ & $A$ & $\gamma$ & $q_0$ &
$\mathrm{RMSE}_E$, GPa \\
\hline
0.30 & 1.0 & 0.3065 & 1.058 & 0.4027 & $7.02\times10^{-7}$ \\
     & 1.2 & 0.3068 & 1.080 & 0.4094 & $2.68\times10^{-8}$ \\
     & 1.4 & 0.3071 & 1.104 & 0.4162 & $8.87\times10^{-10}$ \\
     & 1.6 & 0.3074 & 1.129 & 0.4230 & $1.05\times10^{-6}$ \\
     & 1.8 & 0.3078 & 1.156 & 0.4300 & $1.89\times10^{-7}$ \\
     & 2.0 & 0.3082 & 1.185 & 0.4370 & $3.09\times10^{-8}$ \\
\hline
0.40 & 1.0 & 0.4150 & 4.324 & 0.1121 & 0.0350 \\
     & 1.2 & 0.4226 & 4.437 & 0.1120 & 0.0350 \\
     & 1.4 & 0.4313 & 4.562 & 0.1117 & 0.0350 \\
     & 1.6 & 0.4413 & 4.701 & 0.1111 & 0.0350 \\
     & 1.8 & 0.4529 & 4.856 & 0.1101 & 0.0350 \\
     & 2.0 & 0.4666 & 5.033 & 0.1088 & 0.0350 \\
\hline
0.50 & 1.0 & 0.08018 & 2.072 & 0.1184 & $1.65\times10^{-7}$ \\
     & 1.2 & 0.08031 & 2.087 & 0.1203 & $1.76\times10^{-7}$ \\
     & 1.4 & 0.08044 & 2.102 & 0.1222 & $1.86\times10^{-7}$ \\
     & 1.6 & 0.08058 & 2.118 & 0.1241 & $3.12\times10^{-7}$ \\
     & 1.8 & 0.08073 & 2.135 & 0.1261 & $5.51\times10^{-7}$ \\
\hline
\end{tabular}
\end{table}

\begin{table}
\centering
\caption{Sensitivity of the fitted H2 parameters to the percolation exponent $\beta$ for $z=8$ and $k_B=0.1248~\mathrm{week}^{-1}$.}
\label{tab:beta_H2}
\scriptsize
\setlength{\tabcolsep}{3pt}
\renewcommand{\arraystretch}{1.05}
\resizebox{\columnwidth}{!}{%
\begin{tabular}{ccccccc}
\hline
$\phi$ & $\beta$ & $A_l$ & $A_c$ &
$k_p$, week$^{-1}$ & $t_p$, weeks &
$\mathrm{RMSE}_E$, GPa \\
\hline
0.30 & 1.0 & 0.2504 & 1.0000 & 0.0265 & 16.00 & 0.5982 \\
     & 1.2 & 0.2622 & 1.0000 & 0.0326 & 16.00 & 0.6341 \\
     & 1.4 & 0.1502 & 0.1807 & 0.4653 & 16.89 & 0.3395 \\
     & 1.6 & 0.1502 & 0.1807 & 0.4672 & 16.60 & 0.3395 \\
     & 1.8 & 0.1502 & 0.1807 & 0.4809 & 16.54 & 0.3395 \\
     & 2.0 & 0.1502 & 0.1807 & 0.5101 & 16.74 & 0.3395 \\
\hline
0.40 & 1.0 & 0.06158 & 0.1598 & 0.1947 & 18.78 & 0.0981 \\
     & 1.2 & 0.06158 & 0.1578 & 0.2429 & 18.67 & 0.0981 \\
     & 1.4 & 0.06158 & 0.1578 & 0.2387 & 17.63 & 0.0981 \\
     & 1.6 & 0.06158 & 0.1573 & 0.2761 & 17.79 & 0.0981 \\
     & 1.8 & 0.06158 & 0.1571 & 0.3811 & 19.06 & 0.0981 \\
     & 2.0 & 0.06158 & 0.1571 & 0.3678 & 18.49 & 0.0981 \\
\hline
0.50 & 1.0 & 0.03013 & 0.1317 & 0.0662 & 26.73 & 0.0895 \\
     & 1.2 & 0.03013 & 0.1428 & 0.0717 & 26.29 & 0.0895 \\
     & 1.4 & 0.03013 & 0.1523 & 0.0764 & 25.91 & 0.0895 \\
     & 1.6 & 0.03013 & 0.1604 & 0.0804 & 25.58 & 0.0895 \\
     & 1.8 & 0.03013 & 0.1676 & 0.0840 & 25.30 & 0.0895 \\
     & 2.0 & 0.03013 & 0.1739 & 0.0871 & 25.04 & 0.0895 \\
\hline
\end{tabular}%
}
\end{table}

\bibliography{bibliography}
 
\end{document}